\documentclass[%
 reprint,
 amsmath,amssymb,
 aps,
 prl,
 superscriptaddress,
]{revtex4-2}

\usepackage{graphicx}% Include figure files
\usepackage{dcolumn}% Align table columns on decimal point
\usepackage{bm}% bold math
\usepackage{lineno}
\begin{document}
\preprint{APS/123-QED}

\title{
%The interplay of magnetic configuration, mean-field transport and edge-SOL coupling in shaping the radial electric field in the tokamak edge
%Macroscopic constraints shape the edge radial electric field via a passive turbulent response across tokamak magnetic configurations
%The edge radial electric field as a constrained response to scrape-off-layer dynamics
The edge radial electric field dependence on the tokamak magnetic configuration as a constrained response to mean-field pressure asymmetries %and scrape-off-layer dynamics
}

\newcommand{\MtwoP}{Aix-Marseille Univ., CNRS, Centrale M\'editerran\'ee, M2P2, Marseille, France}
\newcommand{\IRFM}{CEA, IRFM, 13108 Saint-Paul-lez-Durance, France}

\author{M. Lambresa}
\affiliation{\MtwoP}
\affiliation{\IRFM}
\author{R. D\"ull}
\affiliation{\MtwoP}
\author{H. Bufferand}
\affiliation{\IRFM}
\author{G. Ciraolo}
\affiliation{\IRFM}
\author{E. Serre}
\affiliation{\MtwoP}
\author{P. Tamain}
\affiliation{\IRFM}
\author{D. Sales de Oliveira}
\affiliation{\IRFM}
\author{N. Fedorczak}
\affiliation{\IRFM}
\author{P. Ghendrih}
\affiliation{\IRFM}

\begin{abstract}

Understanding the dependence of the edge radial electric field $E_r$ on the magnetic configuration is essential to better predict the transition to the high-confinement mode in tokamaks. In this work, we elucidate the mean-field mechanisms that alone produce the experimentally observed steeper $E_r$ well when the ion $\nabla B$ drift points toward the X-point (favorable configuration) compared with the reversed case (unfavorable configuration). Using 2D mean-field drift-fluid simulations, we reproduce this asymmetry and assess the chain of constraints that generates it. Our results show that steady poloidal pressure asymmetries drive a net radial diamagnetic current that polarizes the flux surfaces close to the separatrix, and $E_r$ responds via a diffusive current representing average turbulent transport of vorticity. These pressure asymmetries are coupled to the radial transport of parallel flows, which is dominated by their inward penetration from the scrape-off layer (SOL). Since the magnetic configuration strongly alters the SOL flow distribution, it directly modulates the SOL-to-edge momentum transfer, thereby shaping the $E_r$  profile. These findings highlight the importance of accounting for mean-field constraints and edge-SOL coupling when interpreting the radial electric field structure.

\end{abstract}

\maketitle

% ==========================================
%\section{Introduction}
% ==========================================

\begin{figure}[t]
    \centering
    \includegraphics[width=0.8\linewidth]{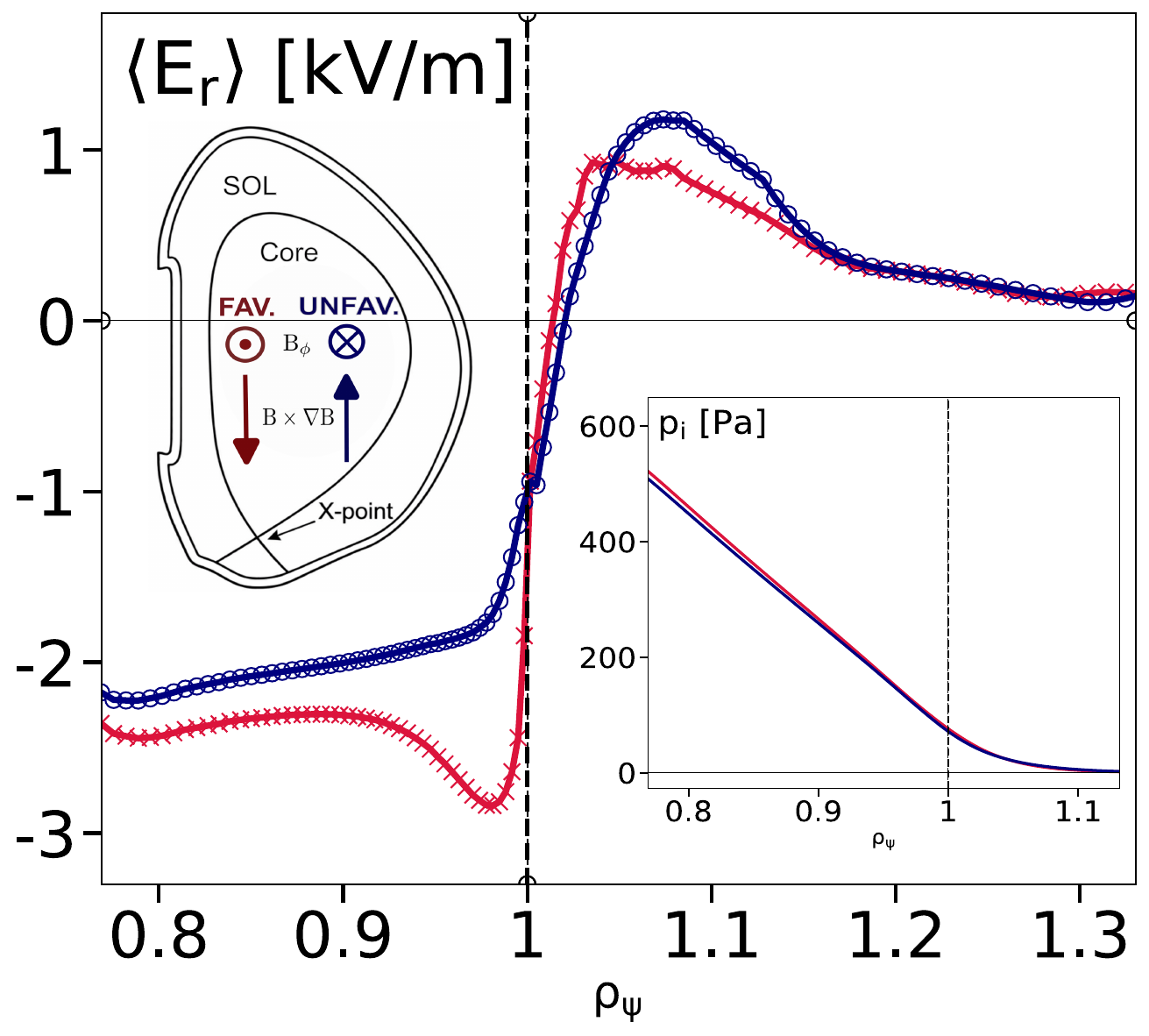}
    \caption{%F.S.A. $E_r$ profiles (main plot) and OMP ion pressure profiles (inset) for the favorable (red) and unfavorable (blue) cases.
    Profiles of the flux-surface average (F.S.A.) of the radial electric field $\langle E_r \rangle$  (main plot). OMP ion pressure is also shown for the favorable (red) and unfavorable (blue) configurations (inset).}
    \label{fig:Er_pressure}
\end{figure}

%The power threshold to access the high-confinement mode (H-mode) depends on the magnetic configuration. Multi-machine experiments have shown that this threshold is lower when the ion $\nabla B$ drift is directed towards the active X-point. This is known as the favorable configuration. Reversing the direction of the toroidal magnetic field $B_T$ or switching the X-point position from the bottom (lower single-null) to the top (upper single-null) of the machine, leads the ion $\nabla B$ drift to point away the X-point. In this scenario, the power threshold for the L-H transition ($P_{LH}$) can increase by more than a factor of two. This is the so-called unfavorable configuration.
The amount of power required to access the high-confinement mode (H-mode) in tokamaks depends on the magnetic configuration. Multi-machine experiments have shown that the power threshold is lower when the ion $\nabla B$ drift is directed towards the active X-point (\textit{favorable configuration}), whereas it can more than double when the drift is directed away from the X-point (\textit{unfavorable configuration})~\cite{Wagner_2007, Carlstrom_1996, ASDEX_1989,LaBombard2005, Meyer_2006, McKee_2009}. The latter condition is achieved either reversing the toroidal magnetic field $B_\varphi$ or changing the magnetic topology from lower to upper single-null.\\
Studies across several tokamaks demonstrate that this threshold asymmetry is directly correlated with the mean radial electric field ($E_r$). In the unfavorable configuration, a shallower $E_r$ well is systematically observed in the edge region during the L-mode phase preceding the transition~\cite{rienacker:tel-05673965, Vermare_2022, Yan2022, Plank_2023, Plank_2023_drifts}. The resulting reduction in $E \times B$ shear is thought to weaken the formation of the edge transport barrier that triggers the transition. Understanding the mechanisms that determine the structure of $E_r$ and its dependence on the magnetic configuration is therefore important to better characterize the L-H transition, a critical requirement for future reactors~\cite{Loarte_2025, Rodriguez-Fernandez_2022}.\\
The origin of the $E_r$ well remains a subject of active debate, concerning neoclassical and turbulence-driven mechanisms, both sensitive to the magnetic configuration. Analytical and numerical models based on neoclassical perpendicular conductivity or kinetic ion orbit losses treat $E_r$ as a response to radial currents required to maintain quasi-neutrality~\cite{Rozhansky_2008, Rozhansky_2001, Rozhansky_2002, Chang_2017, shaing2002direction}. Other studies instead highlight the role of edge turbulence, particularly the influence of non-diffusive, residual contributions of the Reynolds stress that depend on the magnetic configuration~\cite{Fedorczak_2012, Fedorczak_2013, Manz_2016, Manz_2018, Grover_2024, Frei_2026}.\\
Although the $E_r$ well forms inside the separatrix, boundary conditions imposed by the scrape-off layer (SOL) are also suspected to influence its formation. Dependences of $E_r$ and of the L–H transition on X-point position and divertor recycling have been reported on JET, NSTX and COMPASS~\cite{CHANKINA_2017, Battaglia_2013, Hron_2022}. In Alcator C-mod, the unfavorable configuration drives near-sonic SOL flows in the high-field side, believed to propagate in the confined edge and raise the power threshold for the transition~\cite{LaBombard_2004, LaBombard2005}. T
ransport simulations by Rozhansky \emph{et al.} indicated that SOL parallel flows, transferred across the separatrix by anomalous viscosity, modify $E_r$ in a narrow layer inside the separatrix, depending on the ion $\nabla B$ drift direction and the divertor geometry~\cite{Rozhansky_2004, Rozhansky_2006}. How these boundary flows translate into a given $E_r$ profile, and whether they suffice to explain the asymmetry without turbulent momentum sources, remain open questions.\\
The present manuscript addresses these questions with a mean-field approach, in which turbulence enters only through diffusive closures. We show that the dependence of the $E_r$ well on the magnetic configuration follows from a chain of constraints that can be made explicit through the flux-surface-averaged current balance, linking SOL flows, steady pressure asymmetries and the net radial current. Each link is verified quantitatively, and the causal role of SOL-edge coupling is assessed directly by varying the perpendicular transport of parallel flows
.\\
%This letter investigates the mechanisms linking the magnetic configuration, mean-field transport, and the $E_r$ well formation by 2D mean-field simulations with drifts using the SOLEDGE3X code. SOLEDGE3X solves the drift-reduced Braginskii equations and can be operated either as a 2D mean-field transport solver or a 3D first-principles turbulence code~\cite{DULL_2025, Bufferand_2026, tamain2016tokam3x}.\\
% ==========================================
\textit{SOLEDGE3X simulations.} 
% ==========================================
2D mean-field simulations with drifts are performed using the SOLEDGE3X code \cite{DULL_2025, Bufferand_2026, tamain2016tokam3x} for an L-mode scenario of the COMPASS tokamak in full-size, lower single-null geometry. The favorable and unfavorable configurations are simulated by reversing only the toroidal magnetic field direction, while keeping all other setup parameters identical. The computational domain extends radially from an inner boundary in the confined region at normalized midplane radius $\rho_{\psi,min} = 0.77$ up to the first wall.
The input power is $P_{in} = 50$ kW. Neutrals are treated kinetically using the EIRENE code, with a recycling coefficient of 0.93. A gas puff at the OMP maintains the upstream separatrix density at $n_{sep} = 1 \times 10^{19} \; \mathrm{m^{-3}}$ via a feedback loop. %Anomalous cross-field transport is prescribed via constant diffusion coefficients for particles $D_0=0.3 \; \mathrm{m^2/s}$, parallel momentum $\nu_0=0.3 \; \mathrm{m^2/s}$ and energy $\chi_0=0.7 \; \mathrm{m^2/s}$. When SOLEDGE3X operates in mean-field mode, an additional diffusive term is included in the charge balance which is not typically present in transport codes. In our simulations, its coefficient is set to $\zeta_0=0.7 \; \mathrm{m^2/s}$. The physical justification of this term in 2D simulations is discussed below.\\
Anomalous cross-field transport is modeled using a gradient-diffusion closure, with constant coefficients $D_0=0.3 \; \mathrm{m^2/s}$ for particles, $\nu_0=0.3 \; \mathrm{m^2/s}$ for ion parallel momentum, and $\chi_0=0.7 \; \mathrm{m^2/s}$ for electron and ion energy, comparable to COMPASS L-mode transport modelling~\cite{hromasova2021dissertation}.\\
\textit{The charge balance and the diffusion current.}
To account for drifts, the code solves the charge conservation equation $\nabla \cdot \vec{j}_{tot} = 0$. This is formulated as an evolution equation for the generalized vorticity $\Omega$~\cite{BUFFERAND_2017}, linked to the electrostatic potential $\Phi$: $\Omega = \nabla \cdot \Big[\frac{m_i}{B^2}\Big(n \nabla_\perp \Phi + \frac{1}{e}\nabla_\perp p_i \Big)\Big]$.
%\begin{equation}
%    \Omega = \nabla \cdot \Big[\frac{m_i}{B^2}\Big(n \nabla_\perp \Phi + \frac{1}{e}\nabla_\perp p_i \Big)\Big]
%\end{equation}
The total current $\vec{j}_{tot}$ includes parallel $\vec{j}_\parallel$, diamagnetic $\vec{j}_*$, and polarization $\vec{j}_{pola}$ components. Following the approach used for the other evolved fields, an additional diffusion current $\vec{j}_{diff} = \zeta_0 \nabla_\perp \Omega$ is introduced in SOLEDGE3X mean-field simulations, with $\zeta_0=0.7 \; \mathrm{m^2/s}$ in the present study. Physically, this diffusion current represents the anomalous transport of perpendicular momentum caused by unresolved turbulence, thus standing as a diffusive proxy for the turbulent Reynolds stress. It should be emphasized that residual, non-diffusive contributions of the Reynolds stress, typically considered a primary drive of $E_r$ shear and magnetic configuration asymmetries~\cite{Diamond_2009, dif2022transport, sarazin:hal-03096598, Fedorczak_2012, Fedorczak_2013, Manz_2016, Manz_2018, Grover_2024,Frei_2026}, are absent by construction in this formulation. \\%Since $\Omega$ scales with $\nabla^2_\perp \Phi$, the diffusion current $\vec{j}_{diff}$ depends, at leading order, on the second radial derivative of the electric field $\partial_r^2 E_r$. Accounting for this anomalous contribution in the charge balance is essential to recover the results presented later in this study. \\
%We remark that this formulation differs from a classical Ohm's law where the current is purely proportional to $\vec{E}$, assumption known to be physically incorrect for fully-ionized, magnetized plasmas~\cite{Rozhansky_2008}. \\
%Physically, this diffusion current acts as a mean-field proxy for the turbulent Reynolds stress divergence. Crucially, while first-principles turbulence models often treat Reynolds stress as an active driver of the $E_r$ shear, our closure is purely passive: the diffusive nature of $j_{diff}$ inherently seeks to flatten gradients, not create them. The fact that this passive response successfully reproduces the $E_r$ well asymmetry demonstrates that the primary symmetry-breaking mechanism does not stem from a configuration-dependent change in turbulence properties. Instead, the turbulence provides the mediating current required to maintain quasi-neutrality against a distinct, mean-field polarizing source.
\textit{Numerical results.}
The steady-state simulations successfully reproduce the $E_r$ asymmetry between the two configurations, in agreement with multiple experimental observations~\cite{rienacker:tel-05673965,Vermare_2022,Plank_2023_drifts}. %Fig. \ref{fig:Er_pressure} shows the flux-surface average (F.S.A.) of the radial electric field $\langle E_r \rangle$. 
In Fig. \ref{fig:Er_pressure} an $E_r$ well forms inside the separatrix in the favorable configuration, whereas this well is entirely absent in the unfavorable case. Here, we present the F.S.A. of $E_r$ instead of the standard OMP profile, as this averaged value is the primary focus of the analysis in the upcoming section. The trend holds even locally at the midplane.\\
Notably, the observed asymmetry emerges despite nearly identical ion pressure profiles at the OMP, shown in the inset of Fig. \ref{fig:Er_pressure}. According to the ion radial force balance:
\begin{equation}
    E_r = \frac{\nabla_r p_i}{en}  - v_{\theta i}B_{\varphi} + v_{\varphi i} B_{\theta}
    \label{eq: radial force balance}
\end{equation}
Therefore, the diamagnetic term $\nabla p_i /en$ alone is insufficient to explain the discrepancy between the 2 configurations~\cite{rienacker:tel-05673965, Vermare_2022, Plank_2023}. It must originate from variations in flow dynamics or, more precisely, by a different balance of the currents.\\
% ==========================================
\textit{Constraints on $E_r$ formation.}
% ==========================================
%Building on the work of Rozhansky \emph{et al.}~\cite{Rozhansky_2008}, we investigate the physical mechanisms driving the mean radial electric field within the SOLEDGE3X equations. The central idea is that the mean $E_r$ self-organizes to preserve quasi-neutrality, generating a counter-current to balance any polarizing source. This concept provides the framework to establish the causality behind $E_r$ formation, which we summarize below.\\%The complete derivation is reported in \ref{sec:appendix}.\\
We analytically identify the physical mechanisms underlying $E_r$ and the observed asymmetry. The central idea is that the mean $E_r$ self-organizes to preserve quasi-neutrality, generating a counter-current that balances any polarizing source~\cite{Rozhansky_2008}.
Let us consider flux coordinates $(\psi,\theta,\varphi)$, where $\psi$ is the poloidal magnetic flux per radian, and $\theta$ and $\varphi$ are the poloidal and toroidal angles. Integrating the charge conservation equation $\nabla\cdot\vec{j}_{tot} = \nabla\cdot(j_\parallel\vec{b}+\vec{j}_*+\vec{j}_{pola}+\vec{j}_{diff}) = 0$ over the volume enclosed by a closed flux surface $\psi$ and applying the divergence theorem, we obtain that the net radial current crossing the surface must vanish: $I_{tot,\psi} = \oint_{F.S.}\vec{j}_{tot}\cdot d\vec{S} = \int_V\nabla\cdot\vec{j}_{tot}\,dV = 0$, where $d\vec{S} = \nabla\psi\,J\,d\theta\,d\varphi$ and $J$ the Jacobian. This result also holds in the SOLEDGE3X domain, since zero radial current is imposed at its inner boundary.
Dividing $I_{tot,\psi}$ by the differential volume $V'(\psi) = \int J\,d\theta\,d\varphi$ yields the F.S.A. of the contravariant radial component of the current density: $\langle j_{tot}^\psi\rangle = \langle\vec{j}_{tot}\cdot\nabla\psi\rangle = 0$, where $\langle\cdot\rangle = \frac{1}{V'(\psi)}\int\cdot\,J\,d\theta\,d\varphi$ is the F.S.A. operator.
Since $j_\parallel^\psi = j_\parallel\,\vec{b}\cdot\nabla\psi = 0$ identically, and the polarization current vanishes in a mean-field steady state, the balance simplifies to:
\begin{equation}
    \langle j_*^\psi\rangle + \langle j_{diff}^\psi\rangle = 0
    \label{eq:radial_current_balance}
\end{equation}
where $j_*^\psi$ and $j_{diff}^\psi$ are the contravariant radial components of the diamagnetic and diffusion currents.
Eq.~\ref{eq:radial_current_balance} defines the physical origin of $\langle E_r\rangle$ in the closed field line region: the net diamagnetic current crossing a flux surface acts as the polarizing driver, and the mean radial electric field arises to counterbalance it via the diffusion current $\langle j_{diff}^\psi\rangle$.
\begin{figure}[h]
    \centering
    \includegraphics[width=0.8\linewidth]{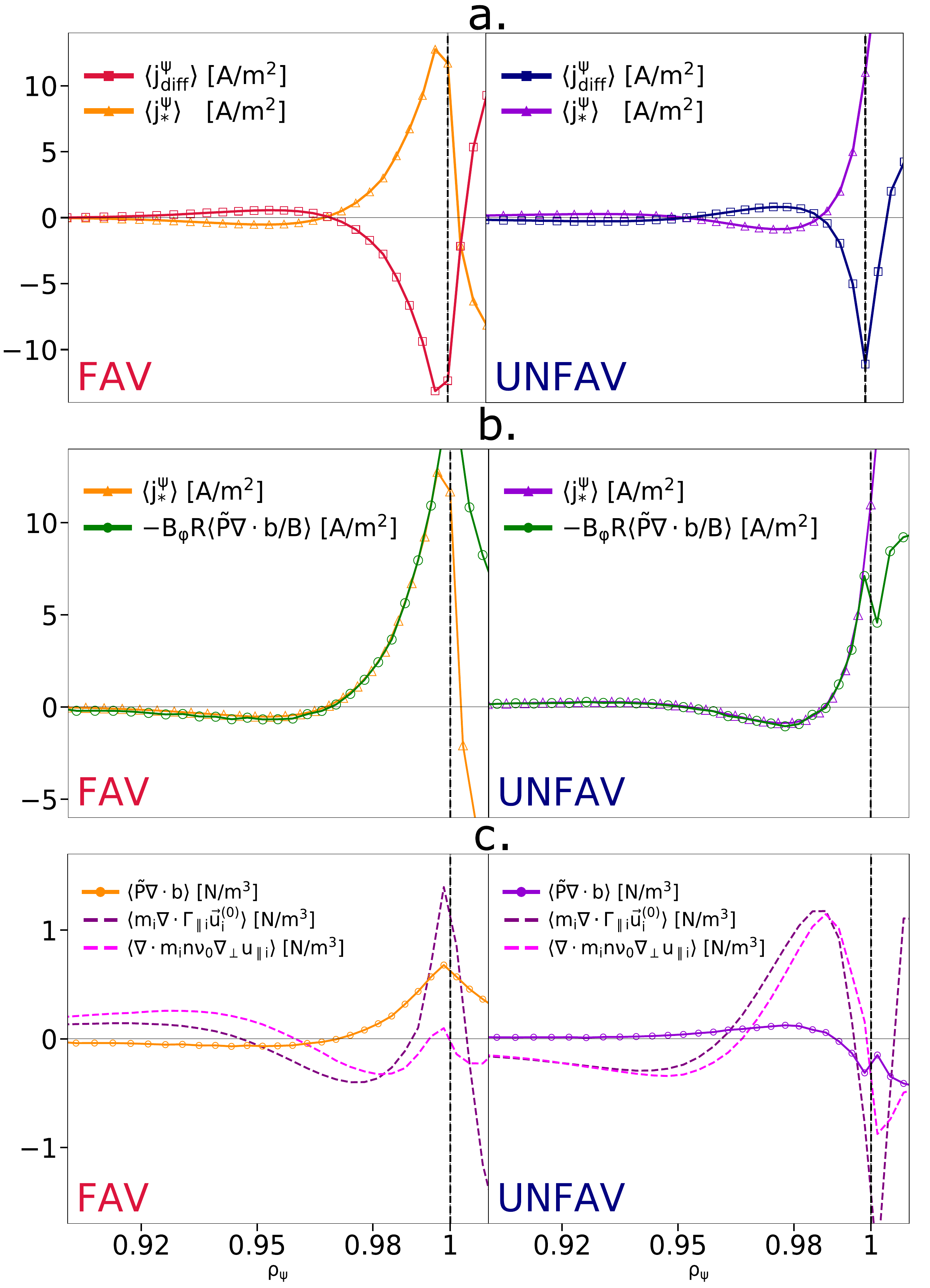}
    \caption{F.S.A. profiles in favorable (FAV) and unfavorable (UNFAV) configurations of: (a) contravariant radial components of the $\vec{j}_*$ (orange/violet) and $\vec{j}_{diff}$ (red/blue) currents, normalized by $\langle | \nabla \psi | \rangle$ (net current per unit area) (b) simulated $\langle j_*^\psi\rangle$ (orange/violet) and its reconstruction via Eq.~\ref{eq:jdia2} using the simulated pressure (green), (c) parallel momentum balance: pressure term (orange/violet), advection (purple), diffusion (magenta) from Eq.~\ref{eq:FSGbalance}.}
    \label{fig:chain}
\end{figure}
Fig.~\ref{fig:chain}.a verifies this relationship in the two simulations: the two currents cancel each other throughout the confined region, as required by Eq.~\ref{eq:radial_current_balance}. Approaching the separatrix, both currents grow in magnitude with configuration-dependent profiles, leading to an $E_r$ well only in the favorable case.
The diamagnetic current arises from the ion and electron diamagnetic drifts, $\vec{j}_* = \vec{B}\times\nabla P/B^2$, where $P = p_i + p_e$ is the total plasma pressure. The radial component of $\vec{j}_*$ depends solely on the poloidally asymmetric part of the pressure~\cite{Rozhansky_2008}, $\tilde{P} = P - \langle P\rangle$. Substituting the expression of $\vec{j}_*$ and considering closed flux surfaces, $\langle j_*^\psi\rangle$ can be written as (see Appendix~\ref{appendix}A):
\begin{equation}
    \langle j_*^\psi\rangle = -2B_\varphi R\,\Big\langle\tilde{P}\,\frac{\nabla\cdot\vec{b}}{B}\Big\rangle
    \label{eq:jdia2}
\end{equation}
where $B_\varphi R$ is constant and $\vec{b} = \vec{B}/B$ is the unit vector along the magnetic field. Eq.~\ref{eq:jdia2} reveals that the net radial diamagnetic current crossing a flux surface emerges from the coupling of the poloidal pressure asymmetries $\tilde{P}$ with the geometric factor $(\nabla\cdot\vec{b})/B$.\\
Fig.~\ref{fig:chain}.b compares the simulated $\langle j_*^\psi\rangle$ with its reconstruction from Eq.~\ref{eq:jdia2} using the simulated pressure. The exact match within the confined region confirms this expression. The structure of $\langle E_r\rangle$, driven by $\langle j_*^\psi\rangle$, therefore depends on how the pressure asymmetries $\tilde{P}$ are distributed along the flux surface. The formation of an $E_r$ well exclusively in the favorable configuration implies that $\tilde{P}$ organizes differently in the two setups, generating a distinct net polarizing source.\\
A direct link exists between pressure asymmetries and parallel momentum balance. Summing the ion and electron parallel momentum equations and neglecting electron inertia, we obtain:
\begin{equation}
    \begin{split}
        \partial_t m_i\Gamma_{\parallel i}
        &+ \nabla\cdot(m_i\Gamma_{\parallel i}\vec{u}_i^{(0)}) - \nabla\cdot(m_i n\nu_0\nabla_\perp u_{\parallel i})\\
        &= -\nabla_\parallel P - \vec{b}\cdot\nabla\cdot\Pi_{\parallel i} + m_i S_{\Gamma_{\parallel i}}
    \end{split}
    \label{eq:GammaBalance}
\end{equation}
where $m_i\Gamma_{\parallel i}$ is the parallel momentum density, $\vec{u}_i^{(0)} = u_{\parallel i}\vec{b} + \vec{u}_{E\times B} + \vec{u}_{\nabla B} - D_0\nabla_\perp n/n$ the advection velocity, $\Pi_{\parallel i}$ the parallel Braginskii viscous tensor and $S_{\Gamma_{\parallel i}}$ the parallel momentum source from plasma-neutral interactions. The third term on the LHS accounts for the anomalous perpendicular transport of ion parallel momentum, governed by the diffusion coefficient $\nu_0$. Taking the F.S.A. of Eq.~\ref{eq:GammaBalance} under steady-state conditions yields:
\begin{equation}
    \begin{split}
        \langle\tilde{P}\,\nabla\cdot\vec{b}\rangle =& \ m_i\langle\nabla\cdot(\Gamma_{\parallel i}\vec{u}_i^{(0)})\rangle - m_i\langle\nabla\cdot(\nu_0 n\nabla_\perp u_{\parallel i})\rangle\\
        &+ \langle\vec{b}\cdot\nabla\cdot\Pi_{\parallel i}\rangle - m_i\langle S_{\Gamma_{\parallel i}}\rangle
    \end{split}
    \label{eq:FSGbalance}
\end{equation}
where we used $\langle\nabla_\parallel P\rangle = \langle\nabla_\parallel\tilde{P}\rangle = \langle\nabla\cdot(\tilde{P}\,\vec{b})\rangle - \langle\tilde{P}\,\nabla\cdot\vec{b}\rangle = -\langle\tilde{P}\,\nabla\cdot\vec{b}\rangle$. By the same F.S.A. property, the first two terms on the RHS reduce to the radial derivatives of the radial fluxes of parallel momentum, i.e. its net advective and diffusive radial transport, kept here in their general form.
Notably, the term on the LHS $ \langle \tilde{P} \nabla \cdot \vec{b} \rangle$ is structurally analogous to the expression derived for $\langle j_*^\psi \rangle$, differing only by a geometric weight. Eq. \ref{eq:FSGbalance} demonstrates that total pressure asymmetries, and consequently the net radial diamagnetic current, are ultimately coupled to the net radial transport and sources of parallel momentum. \\
Fig. \ref{fig:chain}.c reconstructs this balance term by term from the two simulations. Viscous and source terms are negligible and therefore omitted from the plot. The radial transport of parallel momentum enhances close to the separatrix, where the advective and diffusive terms peak. The "efficiency" of this transport depends on the configuration and results in a different net production of pressure asymmetries (and thus $\langle j_*^\psi \rangle$) in the two cases.\\
Together, equations \ref{eq:radial_current_balance}, \ref{eq:jdia2}, and \ref{eq:FSGbalance} establish the chain of constraints behind the $E_r$ formation, directly linking current balance, pressure asymmetries and parallel flows balance.\\
\begin{figure}[t]
    \centering
    \includegraphics[width=0.85\linewidth]{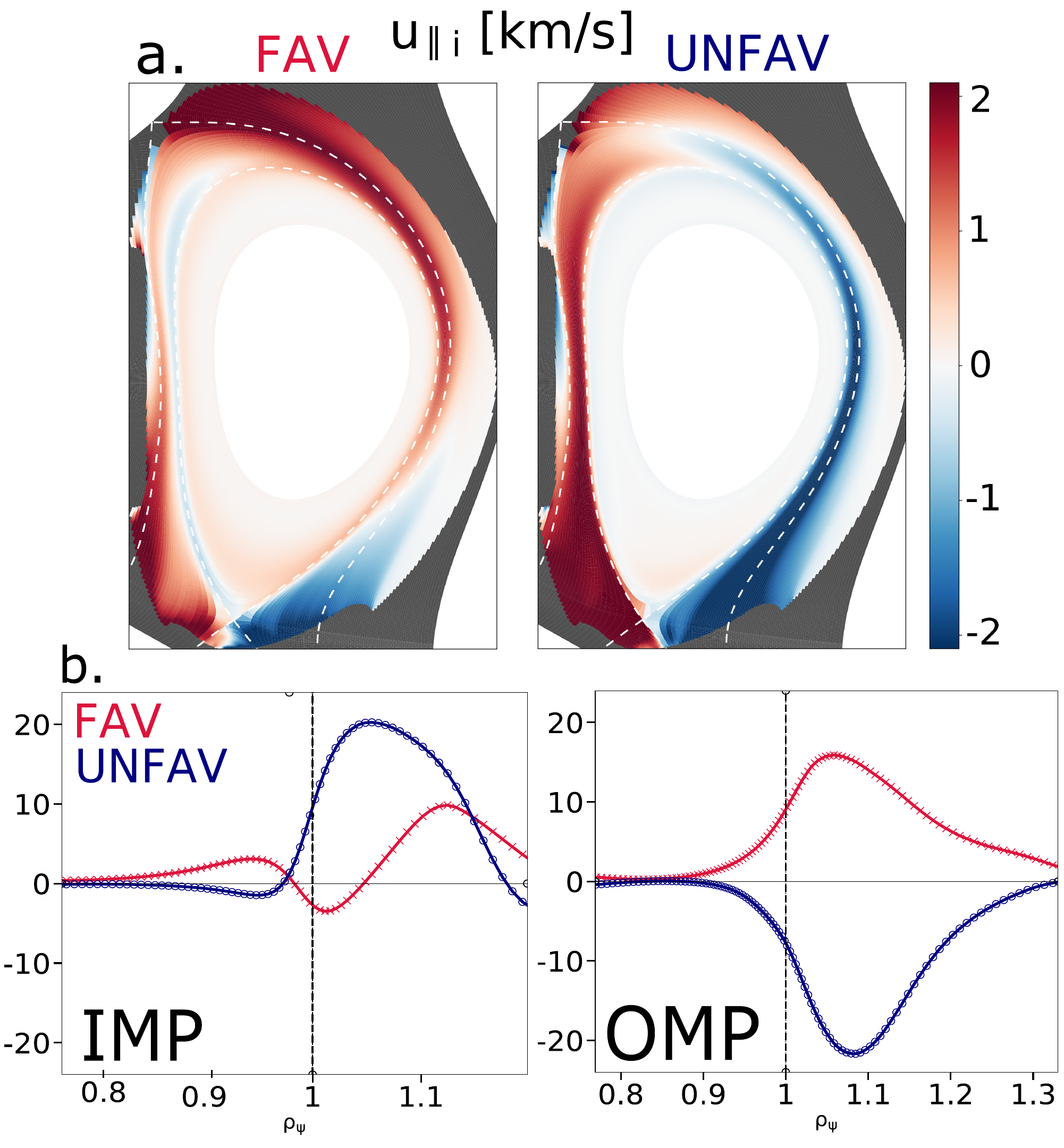}
    \caption{Parallel flow $u_\parallel$ distribution for favorable (FAV) and unfavorable (UNFAV) configurations: (a) 2D maps, (b) IMP and OMP radial profiles. The sign convention follows the direction of $\vec{b}$.}
    \label{fig:parallel_flows}
\end{figure}
% ==========================================
\textit{Role of the SOL boundary condition.}
% ==========================================
The shape of $E_r$ is therefore tied to the net radial transport of parallel momentum via pressure asymmetries. Within the edge, mean-field parallel flows largely consist of return flows that develop to mitigate pressure asymmetries driven by mechanisms such as drift-flow compressibility. In the SOL, however, parallel flows are constrained by plasma-wall interactions, where the velocity must reach at least the plasma sound speed at the sheath entrance~\cite{Riemann_1991}. The competition between ballooned sources, divertor conditions (such as neutral recycling and impurities), and sheath boundary conditions typically dictates their spatial distribution along open flux surfaces. It is well-known that this distribution highly depends on the magnetic configuration~\cite{chankin_1996, CHANKIN_1997, pitts_2007,GUNN2007484, Chankin_2015}.\\ 
Fig. \ref{fig:parallel_flows}.a shows that the reversal of $B_\varphi$ fundamentally reorganizes the SOL flows. In particular, strong parallel flows develop on the high-field side (HFS) only in the unfavorable configuration, in alignment with the findings in C-mod~\cite{LaBombard_2004}.\\
Unlike the other thermodynamic fields, parallel momentum can peak radially outside the separatrix due to the SOL boundary conditions, creating an effective outward radial gradient at the edge-SOL interface. The anomalous diffusion $\nabla \cdot \nu_0n\nabla_\perp u_{\parallel i}$, which naturally opposes the gradient, consequently transfers parallel momentum inward from the SOL to the edge, effectively imposing a boundary condition for the edge parallel flows.
This effect is highlighted in Fig. \ref{fig:parallel_flows}.b. At the OMP, a steep gradient near the separatrix drives an inward diffusion of momentum in both configurations. At the inner midplane (IMP) instead, the strong flows in the unfavorable case force an inward transfer of parallel momentum, while the profile remains much flatter in the favorable case. As suggested by the 2D maps, these local midplane features broadly extend to the entire LFS and HFS, respectively.
The resulting radial diffusion over the entire flux-surface $\langle \nabla \cdot \nu_0n\nabla_\perp u_{\parallel i} \rangle$ bounds the pressure asymmetries $\langle \tilde{P} \nabla \cdot \vec{b} \rangle$ (Eq. \ref{eq:FSGbalance}) differently in the two configuration. By directly modulating the diamagnetic drive in the vicinity of the separatrix, the SOL-to-edge penetration of parallel momentum shapes the $E_r$ asymmetry ~\cite{Rozhansky_2006}.\\
\label{SOL section}
\begin{figure}[t]
    \centering
    \includegraphics[width=0.95\linewidth]{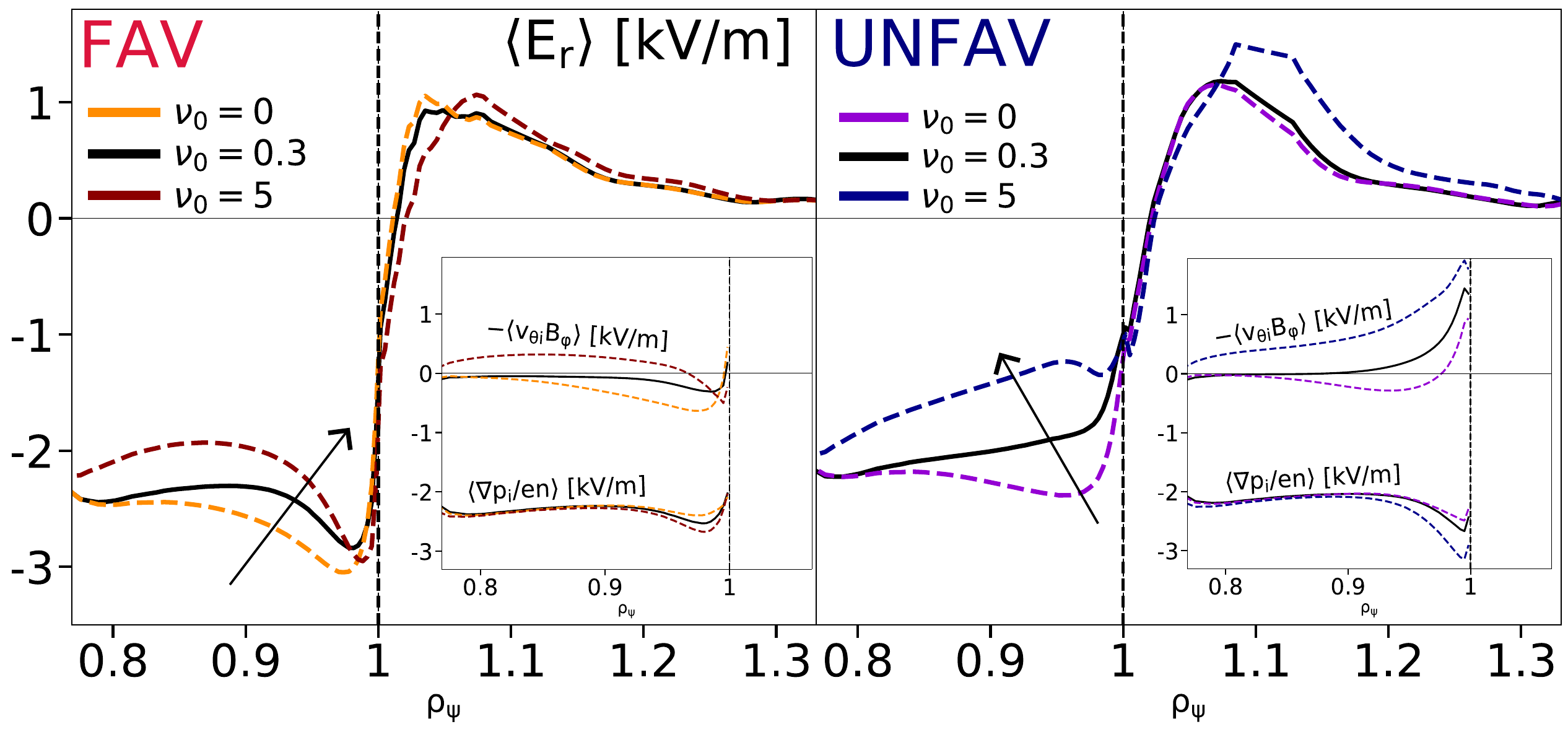}
    \caption{$\langle E_r \rangle$ profiles for a scan of perpendicular viscosity $\nu_0$ (in $m^2/s$) for the favorable (FAV) and unfavorable (UNFAV) cases. Insets: $\langle E_r \rangle$ decomposition according to the F.S.A of Eq. \ref{eq: radial force balance} (the $\langle v_{\varphi i} B_\theta \rangle$ term is negligible and thus omitted).}
    \label{fig:viscosity_scan}
\end{figure}
\textit{Anomalous viscosity scan.}
The input parameter $\nu_0$, which solely controls the perpendicular diffusion of the parallel flow $u_{\parallel i}$, is scanned to investigate the impact of this edge-SOL coupling on the formation of $E_r$.  Three limiting cases are compared for both configurations: the nominal one ($\nu_0 = 0.3 \ \mathrm{m^2/s}$), suppressed diffusion ($\nu_0 = 0$), and high diffusivity ($\nu_0 = 5 \ \mathrm{m^2/s}$).\\
Fig. \ref{fig:viscosity_scan} shows the response of $\langle E_r \rangle$ as $\nu_0$ increases, showing opposing trends between the two configurations. Increasing viscosity steepens the $E_r$ well near the separatrix in the favorable case, while progressively suppressing it in the unfavorable case. According to Eq.~\ref{eq:FSGbalance}, higher $\nu_0$ deepens the penetration of  SOL parallel flows into the confined edge. Interestingly, this enhanced net inward transport across the flux surface amplifies the $E_r$ asymmetry between the two configurations.\\ 
The $E_r$ profile in the unfavorable case appears more sensitive to $\nu_0$, suggesting that the SOL imposes a stricter boundary condition in this configuration. In particular, when the diffusion of $u_{\parallel i}$ is completely suppressed ($\nu_0 = 0$), the unfavorable case recovers a well-like $E_r$ shape, qualitatively similar to the favorable one. Artificially decoupling the SOL-edge transport channel of parallel flows thus yields an $E_r$ well in both configurations, indicating that communication between these two regions drives the observed asymmetry.\\
The insets of Fig. \ref{fig:viscosity_scan} display the decomposition of $\langle E_r \rangle$ according to the F.S.A. of Eq. \ref{eq: radial force balance}. Since here $v_{\theta i} = v_{E\times B,\theta} + v_{*i,\theta}$, Eq. \ref{eq: radial force balance} is an exact identity which cannot establish causality but highlights how the balance between pressure and rotation forces adjusts in a given equilibrium.
In both cases, the diamagnetic term $\langle \nabla_r p_i/en \rangle$ remains largely unchanged across the viscosity scan. Conversely, the $-\langle v_{\theta i} B_\varphi \rangle$ term becomes progressively more positive in the unfavorable case, counteracting $\langle \nabla_r p_i/en \rangle$ and suppressing the well. In the favorable configuration, the trend of $-\langle v_{\theta i} B_\varphi \rangle$ alongside $\nu_0$ is less evident, indicating a less restrictive SOL boundary constraint. The results of the $\nu_0$-scan support the causality presented previously and confirm that the $E_r$ asymmetry depends on the different distribution of SOL parallel flows in the two setups.\\
% ==========================================
\textit{Conclusions.}
% ==========================================
%This study demonstrates that the shaping dependence of the edge radial electric field $E_r$  on the tokamak magnetic configuration  can be predicted by considering solely mean-field mechanisms. In agreement with experiments, 2D mean-field SOLEDGE3X simulations show that $E_r$ forms a steeper well near the separatrix in the favorable configuration compared to the unfavorable configuration. This behavior is fundamentally linked to the diffusive current term in the charge balance equation, which acts as a proxy for anomalous vorticity transport driven by unresolved turbulence but neglects any source-like component of the turbulent Reynolds stress.
%Here, the primary driver of the observed asymmetry is the net radial diamagnetic current crossing a closed flux surface, which induces an $E_r$ response via the diffusive current to neutralize this polarizing source. The diamagnetic drive is governed by steady pressure asymmetries, intrinsically coupled to the radial transport of parallel momentum. Since the magnetic configuration significantly alters the distribution of parallel flows in the SOL, it directly modulates the SOL-to-edge parallel momentum penetration. The resulting pressure asymmetries generate different net diamagnetic currents, ultimately shaping the distinct $E_r$ profiles near the separatrix.  Given that the SOL state is highly sensitive to the magnetic configuration, it is reasonable to believe that it can significantly influence the confined plasma just inside the separatrix. 
This study shows that the dependence of the edge $E_r$ on the tokamak magnetic configuration can be captured by mean-field mechanisms alone. In agreement with experiments, 2D mean-field SOLEDGE3X simulations produce a deeper $E_r$ well near the separatrix in the favorable configuration. The flux-surface-averaged current balance identifies analytically the causal chain within our model: the net radial diamagnetic current, set by steady pressure asymmetries, polarizes the flux surface, and $E_r$ responds through the diffusive current to maintain quasi-neutrality. The pressure asymmetries are in turn bounded by the radial transport of parallel momentum, dominated near the separatrix by the penetration of SOL flows, whose distribution depends on the magnetic configuration. Suppressing this coupling reduces the dependence of the $E_r$ well on the configuration, whereas strengthening it enhances the asymmetry. These findings highlight the critical role of the SOL in determining edge plasma conditions, a boundary effect that demands careful treatment in numerical simulations. They also identify pressure asymmetries as the link between boundary flows and the polarizing source. Since this source (Eq.~\ref{eq:jdia2}) results from their coupling with the geometric factor $(\nabla\cdot\vec b)/B$, the flux-surface shape itself also constrains $E_r$: even at fixed pressure asymmetries, a different geometry yields a different polarizing source. This mechanism may contribute to the stronger $E_r$ well recently observed in negative-triangularity plasmas~\cite{Rienäcker_2026}.\\
Finally, we remark that although the $E_r$ asymmetry is mediated by a turbulence-proxy term (the diffusion current), its origin lies in the equilibrium properties of the system, particularly steady pressure asymmetries. Recent studies attribute the deeper $E_r$ well in the favorable configuration to turbulence-driven flows~\cite{Frei_2026, Grover_2024, Fedorczak_2012, DeLucca_2026}. Our results do not exclude such a contribution. They show, however, that the SOL-imposed mean background alone produces an asymmetry of the observed sign, without residual components of the Reynolds stress. Since turbulence develops on this same background, the two contributions are expected to coexist, and their relative weight can only be assessed by evaluating the full current balance at statistical steady state. 
\\

\textit{Data availability.} 
The data that support the findings of this article are not publicly available upon publication because it is not technically feasible and/or the cost of preparing, depositing, and hosting the data would be prohibitive within the terms of this research project. The data are available from the authors upon reasonable request.
\\
\\
\textit{Acknowledgements.}
The authors thank the COMPASS team for providing the magnetic equilibrium and wall geometry used in the simulations. This work has been carried out within the framework of the EUROfusion Consortium, funded by the European Union via the Euratom Research and Training Programme (Grant Agreement No~101052200 --- EUROfusion). Views and opinions expressed are however those of the author(s) only and do not necessarily reflect those of the European Union or the European Commission. Neither the European Union nor the European Commission can be held responsible for them. This project was provided with computing HPC and storage resources by GENCI at CINES and TGCC thanks to Grant 2025-A0180510482 on Joliot Curie and Adastra. We acknowledge the EuroHPC Joint Undertaking for awarding this project access to the EuroHPC supercomputer PITAGORA, hosted by CINECA (Italy) and the PITAGORA consortium through an EuroHPC Access call.

\appendix
\label{appendix}
\section{Appendix A: Expansion of the Radial Diamagnetic Current}
We detail here the derivation of Eq.~\ref{eq:jdia2}. The contravariant radial component of the diamagnetic current is $j_*^\psi = (\vec{B}\times\nabla P/B^2)\cdot\nabla\psi$, where $P$ is the total pressure and $\nabla\psi$ the contravariant radial basis vector. Decomposing the pressure into its F.S.A. and an asymmetric part, $P = \langle P\rangle + \tilde{P}$, we note that the gradient $\nabla\langle P\rangle$ is parallel to $\nabla\psi$. Thus, the contribution of $\langle P\rangle$ to $j_*^\psi$ vanishes, leaving only the asymmetries $\tilde{P}$. Using the vector identity $(\vec{B}\times\nabla\tilde{P})\cdot\nabla\psi = -\nabla\tilde{P}\cdot(\vec{B}\times\nabla\psi)$ and applying the product rule for the divergence leads to:
$$
j_*^\psi = -\nabla\cdot\left(\tilde{P}\,\frac{\vec{B}\times\nabla\psi}{B^2}\right) + \tilde{P}\,\nabla\cdot\left(\frac{\vec{B}\times\nabla\psi}{B^2}\right)
$$
We apply the F.S.A. operator, whose property $\langle\nabla\cdot\vec{A}\rangle = \frac{1}{V'(\psi)}\frac{\partial}{\partial\psi}\left[V'(\psi)\langle\vec{A}\cdot\nabla\psi\rangle\right]$ makes the first term vanish within closed flux surfaces, since $(\vec{B}\times\nabla\psi)\cdot\nabla\psi = 0$. We thus obtain:
$$
\langle j_*^\psi\rangle = \langle\tilde{P}\,\mathcal{K}\rangle, \quad \text{where} \quad \mathcal{K} = \nabla\cdot\left(\frac{\vec{B}\times\nabla\psi}{B^2}\right)
$$
In axisymmetric toroidal geometry, the magnetic field is expressed as $\vec{B} = B_\varphi R\,\nabla\varphi + \nabla\psi\times\nabla\varphi$, with $B_\varphi R$ constant, which gives $\vec{B}\times\nabla\psi = B_\varphi R\,\nabla\varphi\times\nabla\psi + |\nabla\psi|^2\nabla\varphi$. The divergence of the second term vanishes, since $\nabla\cdot(f\nabla\varphi) = \nabla f\cdot\nabla\varphi + f\,\nabla^2\varphi = 0$ for any axisymmetric function $f$. For the first term, we use $\nabla\cdot(\nabla\varphi\times\nabla\psi) = 0$ and $\nabla\varphi\times\nabla\psi = -\vec{B}_p$, where $\vec{B}_p$ is the poloidal field. Since $\nabla\varphi\cdot\nabla B = 0$ due to axisymmetry, $\vec{B}_p\cdot\nabla B = \vec{B}\cdot\nabla B$, and consequently:
$$
\mathcal{K} = -B_\varphi R\,\vec{B}\cdot\nabla\left(\frac{1}{B^2}\right) = \frac{2B_\varphi R}{B^3}\,(\vec{B}\cdot\nabla B)
$$
Finally, using the definition $\nabla\cdot\vec{b} = \nabla\cdot(\vec{B}/B) = -(\vec{B}\cdot\nabla B)/B^2$, we can substitute $\vec{B}\cdot\nabla B = -B^2\,\nabla\cdot\vec{b}$ into $\mathcal{K}$ to find $\mathcal{K} = -2B_\varphi R\,(\nabla\cdot\vec{b})/B$. Inserting this geometric factor back into the F.S.A. yields the final expression of Eq.~\ref{eq:jdia2}:
$$
\langle j_*^\psi\rangle = -2B_\varphi R\left\langle\tilde{P}\,\frac{\nabla\cdot\vec{b}}{B}\right\rangle
$$
Thus, the net radial diamagnetic current is determined by the coupling between the pressure asymmetries and the geometric factor $(\nabla\cdot\vec{b})/B$.

%\section{Appendix A: Expansion of the Radial Diamagnetic Current}
%We detail here the derivation of Eq.~\ref{eq:jdia2}, assuming axisymmetry and the magnetic field representation $\vec{B} = B_\varphi R\,\nabla\varphi + \nabla\psi\times\nabla\varphi$, with $B_\varphi R$ constant. The contravariant radial component of the diamagnetic current $\vec{j}_* = \vec{B}\times\nabla P/B^2$ reads
%$$
%j_*^\psi = \frac{(\vec{B}\times\nabla P)\cdot\nabla\psi}{B^2} = \frac{\vec{B}\cdot(\nabla P\times\nabla\psi)}{B^2}.
%$$
%%%\langle j_*^\psi\rangle = B_\varphi R\left\langle\frac{\nabla_\parallel\tilde{P}}{B}\right\rangle = -2B_\varphi R\left\langle\tilde{P}\,\frac{\nabla\cdot\vec{b}}{B}\right\rangle.
%$$
%This result is exact under axisymmetry and requires no low-$\beta$ approximation. The net radial diamagnetic current is thus set by the coupling between the pressure asymmetries and the geometric factor $(\nabla\cdot\vec{b})/B$. Note that the sign of the right-hand side depends on the poloidal field convention: it is reversed for $\vec{B}_p = \nabla\varphi\times\nabla\psi$.

\bibliography{references}% Produces the bibliography via BibTeX.

\end{document}